\documentclass[12pt,a4paper]{article}

\usepackage[utf8]{inputenc}
\usepackage[T1]{fontenc}
\usepackage{amsmath,amssymb,amsthm}
\usepackage[margin=2.5cm]{geometry}
\usepackage{hyperref}
\usepackage{xcolor}

\newtheorem{theorem}{Theorem}[section]
\newtheorem{proposition}[theorem]{Proposition}
\newtheorem{lemma}[theorem]{Lemma}
\newtheorem{corollary}[theorem]{Corollary}
\newtheorem*{mconjecture}{Mokhov's Conjecture}
\theoremstyle{definition}

\theoremstyle{remark}
\newtheorem{remark}[theorem]{Remark}

\newcommand{\hA}{\hat{\mathcal A}}
\newcommand{\hF}{\hat{\mathcal F}}
\newcommand{\hB}{\hat{\mathcal B}}
\newcommand{\cA}{\mathcal A}
\newcommand{\cF}{\mathcal F}
\newcommand{\degu}{\deg_u}
\newcommand{\degt}{\deg_\theta}
\newcommand{\pa}{\partial_x}
\newcommand{\dev}{\partial}
\newcommand{\R}{\mathbb{R}}

\DeclareMathOperator{\wt}{wt}

\newcommand*{\fd}
[2]{\mathchoice{\frac{\delta#1}{\delta#2}}
  {\delta #1/\delta#2}{\delta#1/\delta#2}{\delta#1/\delta#2}}

\title{Doyle--Pot\"emin canonical form \\
  of homogeneous Hamiltonian operators}
\author{Matteo Casati$^{1}$ \and Raffaele Vitolo$^{2}$\\[2mm]
\small $^{1}$School of Mathematics and Statistics, Ningbo University,
\\
\small Ningbo 315211, P.~R.~China,
\\ \small\texttt{matteo@nbu.edu.cn}\\
\small $^{2}$Dipartimento di Matematica e Fisica ``E.~De Giorgi'',
Universit\`a del Salento
\\
\small 73100 Lecce, Italy
\\
\small and INFN, Sezione di Lecce
\\
\small\texttt{raffaele.vitolo@unisalento.it}
}

\date{\today}

\begin{document}
\maketitle

\begin{abstract}
  Let $P$ be a homogeneous Hamiltonian operator with nondegenerate leading
  coefficient. It is known from the
  independent work of Doyle and Pot\"emin that among its coefficients there are Christoffel
  symbols of a flat and torsionless linear connection.  With respect to flat
  coordinates of such a connection, any operator of order $2$ and $3$ can be
  factorized as $P=\partial_x\circ Q\circ \partial_x$, where $Q$ is a
  homogeneous operator of order $0$, $1$, respectively. We prove that this
  factorization holds for operators of arbitrary order. This solves a
  decades-old conjecture posed by O. Mokhov in 1998.
\end{abstract}

\tableofcontents

\section{Introduction}

Hamiltonian formalism for PDEs was introduced in 1970 in a seminal paper by
Zakharov and Faddeev \cite{ZF1971}. That framework was fundamental in order to
develop several approaches to integrability of PDEs. A Hamiltonian system of
evolutionary PDEs takes the form
\begin{displaymath}
  u^i_t = P^{ij}\left(\frac{\delta H}{\delta u^j}\right),\qquad
  i,j=1,\ldots, n,
\end{displaymath}
where $u^i= u^i(t,x)$ (we will only deal with the case of two independent
variables), $H$ is a Hamiltonian density, $\delta/\delta u^i$ is the
variational derivative and $P^{ij}=p^{ij}_sD_x^s$ is a differential operator
with coefficients $p^{ij}_s = p^{ij}_s(u^h,u^{k,p})$, $u^{i,p} = D_x^p(u^i)$.
The operator $P$ is required to define a Lie algebra bracket on the space of
local functionals:
\begin{equation}\label{eq:Pbracket}
  \{F,G\}_P = \int \fd{F}{u^i}P^{ij}\fd{G}{u^j}\,dx;
\end{equation}
skew-symmetry and the Jacobi property translate into differential equations
that the coefficients of $P$ must satisfy. These can be formulated in a
coordinate-free way
\cite{BDSK2009,BKV1999,Dorfman1993,MagriMorosi1984,Olver1993} by requiring
that:
\begin{itemize}
\item the operator $P$ is formally skew-adjoint: $P^* = - P$;
\item the following Schouten bracket vanishes: $[P,P]=0$;
\end{itemize}
more details on the operations can be found in next Section.

In the spirit of a geometric approach it was natural to develop `covariant'
constructions of the Hamiltonian formalism. In this sense, Dubrovin and Novikov
introduced the concept of \emph{homogeneous operator} \cite{DN1983,DN1984}. Let
us give the weight $s$ to any $x$-derivative repeated $s$-times, like $u^{i,s}$
or $D_x^s$, and assume that the weight of the product $u^{i,s} u^{j,p}$ is
$s+p$.  A homogeneous Hamiltonian operator of Dubrovin--Novikov type of weight
$K$ is
\begin{equation}\label{eq:DN}
  P^{ij}=\sum_{r=0}^{K}p_r^{ij}\,D_x^{K-r},
  \qquad
  p_r^{ij}= \sum_{\lambda\,\vdash r}
  p^{ij}_{\lambda\,k_1\cdots k_m}(u)\;
  u^{k_1,\lambda_1}\cdots u^{k_m,\lambda_m},
\end{equation}
where $\lambda \vdash r$ stands for an integer partition $\lambda $ of $r$; when 
$r=0$, $p_0^{ij}=g^{ij}(u)$. We will only consider the nondegenerate case
$\det g\neq0$, and denote $g_{ij}=(g^{ij})^{-1}$. Each $p_r$ is a differential
polynomial of weight $r$; when $r>0$ its monomials are labelled by 
$\lambda=(\lambda_1,\dots,\lambda_m)$, where $1\leq \lambda_i\leq r$, $i=1$, \dots, 
$m$ and $1\leq m \leq r$. Note that an operator of weight $K$ is also of
order of derivation $K$.

It can be easily realized that homogeneous operators are form-invariant with
respect to changes of dependent variables of the form
$\bar{u}^i = \phi^i(u^j)$.  Let $r<K-1$; using the leading coefficient and the coefficients
of the terms linear in $u^{i,K-r}$ in $p_r$, it is possible to introduce the
functions $\Gamma^i_{(r)jk} = -\binom{K}{r}^{-1} g_{jp}p^{pi}_{(K-r)k}$, $r=0$, \dots, $K-1$.
It is not difficult to show that, under a transformation of the dependent variables,
$\Gamma^i_{(r)jk}$ transform as Christoffel symbols of linear connections.

In \cite{Novikov1985} it was conjectured that the Hamiltonian property of any
homogeneous Hamiltonian operator implied that the connection $\Gamma^i_{(0)jk}$
is torsionless and flat; that was later independently proved by Doyle and
Pot\"emin \cite{D93,Potemin1991,Potemin1997}. The other connections
$\Gamma^i_{(r)jk}$, $r=1$, \dots, $K-1$ are, in general, neither torsionless nor flat.
It was, neverheless, recently proved that there exist $K$ linear combinations of
$\Gamma_{(0)}, \ldots,\Gamma_{(K-1)}$, with coefficients summing to 1, that are
flat (but not necessarily torsionless) \cite{CC}.

It was later conjectured by O. Mokhov in \cite{Mokhov1998RMS,Mokhov1998Harwood}
that, in flat coordinates of $\Gamma_{(0)}$, a homogeneous Hamiltonian operator
of weight $K$ can be factorized as
\begin{equation}
  \label{eq:1}
  P = D_x\circ Q\circ D_x,
\end{equation}
where $Q$ is a homogeneous operator (not necessarily Hamiltonian!) of weight
$K-2$. The claim was substantiated by the fact that the statement holds for
$K=2$ and $K=3$, thanks to the work by Doyle and Pot\"emin.

Recently, the interest in conjecture was revived in~\cite{LSV2024}, as it was
proved that homogeneous operators that factorize as in~\eqref{eq:1}, even if
not necessarily Hamiltonian, are form-invariant under projective reciprocal
transformations. That was first observed in \cite{FPV} for $K=3$ and then
in~\cite{VV2023} for $K=2$. Moreover, as it was remarked in~\cite{LSV2024}, all
higher order operators in the Dubrovin--Zhang hierarchies have the above form;
see \cite{BPS12a,BPS12b}.

In this paper, we will prove Mokhov's conjecture.

In particular, after exposing preliminary material in Section 2, we will deal
with the technical basis of our analysis in Section 3. Then, we re-prove the
conjecture in the known cases $K=2$ and $K=3$ using an argument that we
generalize in Section 4, where we prove the general statement of the
conjecture.

\subsection*{Acknowledgements}
RV is indebted with S. Shadrin for initial discussions on Mokhov's conjecture, which took place during RV's stay in Amsterdam supported by the Netherlands Organization
for Scientific Research.

MC acknowledges the hospitality and the support of the Dipartimento di Matematica e Fisica ``E. De Giorgi'' of the University of Salento, Lecce, Italy, where this research project was initiated.

RV acknowledges the hospitality of Chuanzhong Li
(Shandong University of Science and Technology) and of the School of Mathematics and Statistics of Ningbo University, during which part of this
resarch project was completed. 

MC was partially supported by the Natural Science Foundation of China (grants no.~12101341 and 12431008); RV and MC were financially supported by the Dipartimento di Matematica e
Fisica ``E. De Giorgi'' of the Universit\`a del Salento and the research
project MMNLP of the CSN4 of INFN, Sezione di Lecce.

During the preparation of this manuscript, the authors used Anthropic Claude Opus 5.5 to assist with the development of the proofs. All AI-assisted content was reviewed, verified, and revised as necessary by the authors. The authors take full responsibility for the accuracy, originality, and entire content of the manuscript.

\section{Hamiltonian operators in the
  \texorpdfstring{$\theta$}{theta}-formalism}
We present the theory of homogeneous Hamiltonian operators (also called,
referencing to the brackets they define in \eqref{eq:Pbracket}, Poisson
brackets of differential-geometric type or Dubrovin-Novikov (DN) brackets) in
the spirit of the formal calculus of variations, along the lines of
\cite{Getzler2002,LZ1, LZ2} and many others.

\subsection{Differential polynomials and local
  \texorpdfstring{$p$}{p}-vectors}
Let $M$ be a smooth manifold of dimension $n$, and consider smooth functions
$\R\times S^1\to M$. Chosen a local chart $U=\{u^1,\ldots, u^n\}$ on $M$, such
functions are the $u^i(t,x)$ introduced in Section 1. We define the
\emph{algebra of differential polynomials} (in the generators,
i.e. coordinates, $U$) $\cA$ as the differential algebra of formal power series
in $u^{i,s}$, $i=1,\ldots,n$, $s\geq 1$ with coefficients that are smooth
functions of $u^i=u^{i,0}$, endowed with the (even) derivation
\begin{equation}
  \pa=\sum_{i=1}^n\left(u^{i,1}\frac{\dev}{\dev u^i}+
  \sum_{s\geq 1} u^{i,s+1}\frac{\dev}{\dev u^{i,s}}\right).
\end{equation}
In \cite{LZ1}, $\cA$ is shown to be the subalgebra of $C^{\infty}(J^\infty(M))$
of functions depending polynomially in the jet variables in a given chart, and
therefore in all the local charts. We call $\pa$ the \emph{total derivative} on
$\cA$, since it is nothing else than the total derivative $D_x$ restricted to
differential polynomials. We introduce two different gradations on $\cA$, that
we call, respectively, the \emph{weight} $\wt$ (this is called ``standard
degree'' in \cite{CC}) and \emph{jet degree} $\deg_u$, with
\begin{align*}
  \wt u^{i,s}&=s,&\deg_u u^{i,s}&=1\quad\text{for $s\geq 1$,}&\deg_u u^i&=0.
\end{align*}
Note that the total derivative is homogeneous for the weight ($\wt\pa=1$) and
splits into two homogeneous terms for the jet degree
\begin{align}\label{eq:pa-split}
  \pa&=\dev_0+\dev_1,&\dev_0&=\sum_{i=1}^n\sum_{s\geq 1} u^{i,s+1}
  \frac{\dev}{\dev u^{i,s}},&\dev_1&=\sum_{i=1}^n u^{i,1}\frac{\dev}{\dev u^i}.
\end{align}
We denote as $[f]_k$ the homogeneous component of jet degree $k$ of $f$; note
that $\dev_0=[\dev_x]_0$ is $C^{\infty}(U)$-linear, since it does not derive
the coefficients of the differential polynomials. In the following, summation
over repeated indices is implied; the bounds are the ``natural'' ones unless
explicitly stated.

We denote the quotient space $\cA/\dev_x\cA$ with $\cF$; in the spirit of the
formal calculus of variations, we identify the elements of $\cF$ with the
\emph{local functionals} and we denote the projection map $\cA\to\cF$ by
$\int$.

A local $p$-vector \cite{GD1980,K1980} (or a variational $p$-vector, see \cite{IVV2002,IVV2004}, or
a functional $p$-vector, see \cite{Olver1993}) is a linear $p$-alternating map
from $\cF$ to itself of the form
\[
  B(F_1,\ldots,F_p)=\int\left(B^{i_1i_2\cdots i_p}_{s_1s_2\cdots
      s_p}\dev_x^{s_1}\left(\frac{\delta F_1}{\delta
        u^{i_1}}\right)\dev_x^{s_2}\left(\frac{\delta F_2}{\delta
        u^{i_2}}\right)\cdots\dev_x^{s_p}\left(\frac{\delta F_p}{\delta
        u^{i_p}}\right)\right),
\]
with $B^{i_1\cdots}_{s_1\cdots}\in\cA$ and where
$\frac{\delta}{\delta u^i}=\sum_{s\geq0}(-\dev_x)^s\frac{\dev}{\dev u^{i,s}}$
is the variational derivative with respect of $u$; since it is immediate to
verify that $\frac{\delta}{\delta u^i}\dev_x=0$, the variational derivative is
a well-defined linear map $\cF\to\cA$. Observe that, for a 2-vector, we have
\begin{equation}\label{eq:bivector}
  B(F_1,F_2)=\int B^{ij}_{st}\dev_x^{s}
  \left(\frac{\delta F_1}{\delta u^i}\right)
  \dev_x^{t}\left(\frac{\delta F_2}{\delta u^j}\right)=
  \int \frac{\delta F_1}{\delta u^i}p^{ij}_s
  \dev_x^{K-s}\left(\frac{\delta F_2}{\delta u^j}\right),
\end{equation}
where the second expression is obtained by integration by parts; we can then
see that local bivectors are in one-to-one correspondence with skew-adjoint
differential operators (see, for instance, \cite{BKV1999,Olver1993}).

\subsection{Homogeneous Hamiltonian operators}

A homogeneous differential operator of weight $K\ge1$ is
\begin{equation}\label{eq:op-def}
  P^{ij}=\sum_{r=0}^K p_{r}^{ij}D_x^{K-r},\qquad p_r^{ij}\in\cA,\qquad
  \wt p_r^{ij}=r.
\end{equation}
The total derivative $D_x$ acts on $\cA$ as $\pa$ and on functions explicitly
depending on $x$ as $\frac{\dev}{\dev x}$: for our purposes, since we do not
deal with the latter ones, we can replace $D_x$ with $\pa$ from here on.

We assume that $g^{ij}:=p_0^{ij}$ is a nondegenerate matrix. Observe that,
since $\wt p_0=0$, $g^{ij}$ depend only on $u^{1},\ldots u^n$ but not on the
jet variables.

A differential operator of the form \eqref{eq:op-def} is skew-adjoint if
$P^*=-P$, or, in coordinates, if
$\sum_r (-\pa)^{K-r} p^{ji}_{r} = - \sum_r p^{ij}_{r}\pa^{K-r}$. At the top order
$p_0$, this implies
\begin{equation}\label{eq:gparity}
  g^{ji}=(-1)^{K+1}g^{ij}.
\end{equation}

For $r>0$, let
\begin{equation}
  p_r^{ij}=p^{ij}_{(r)l}u^{l,K-r}+\kappa^{ij}_{(r)},
\end{equation}
with $\wt p^{ij}_{(r)l}=\deg_u p^{ij}_{(r)l}=0$, $\wt \kappa^{ij}_{(r)}=r$,
$\deg_u \kappa^{ij}_{(r)}\geq 2$. In other words, $p^{ij}_{(r)l}$ follow the
notation introduced in \eqref{eq:DN} and are the coefficients of the linear
terms in the jet variables, while $\kappa^{ij}_{(r)}$ collects all the
monomials of higher jet degree, one for each partition of $r$ with at least two
parts. In particular, for $p_K$ we drop the lower index of $\kappa$ and denote
\begin{equation}\label{eq:P0}
  p_K^{ij}=p^{ij}_{(K)l}\,u^{l,K}+\kappa^{ij}.
\end{equation}
We call $\kappa$ the \emph{nonlinear zeroth-order term} of the operator; it is
well known (see \cite{D93,Potemin1997,CC}) that
\begin{equation}\label{eq:Christ}
  \Gamma_{(0)ij}^k=-g_{il}p^{lk}_{(K)j}
\end{equation}
transform as the Christoffel symbols of a linear connection, under
transformations of the dependent variables.
\begin{remark}
  Observe that in \cite{CC} the terms of a local homogeneous operator of order
  (i.e. weight) $K$ are written as $P^{ij}=\sum P^{ij}_s D_x^s$, and therefore
  $\wt P^{ij}_s=K-s$. This explains why the connection defined by $p_{(K)}$ is
  called $\Gamma_{(0)}$.
\end{remark}

A local differential operator $P^{ij}$ is said to be \emph{Hamiltonian} if the
bracket
\begin{equation}\label{eq:poissbracket}
  \{F,G\}:=\int\frac{\delta F}{\delta u^i}P^{ij}
  \left(\frac{\delta G}{\delta u^j}\right)
\end{equation}
is skew-symmetric and satisfies the Jacobi identity
\[\{F,\{G,H\}\}+\{G,\{H,F\}\}+\{H,\{F,G\}\}=0
\] for any triple of local functionals $F,G,H$. The skew-symmetry is equivalent
to the skew-adjointness of $P^{ij}$; the fulfilment of the Jacobi identity can
be shown to be equivalent to several operatorial identities (see, for example,
\cite{BKV1999,Dorfman1993,GD1980,Olver1993}); in this paper, we characterize
the operator by requiring that the \emph{variational Schouten bracket} $[P,P]$
of the corresponding bivector \eqref{eq:bivector} vanishes.

\subsection{The \texorpdfstring{$\theta$}{theta}-formalism}

The theory of local $p$-vectors can be reformulated on the infinite order jet
space of a supermanifold \cite{Getzler2002} (see also \cite{IVV2004}). Here we
summarize that formalization.

Let $\hA$ be the algebra of power series in the \emph{odd} variables
$\theta_i^s$, $i=1,\ldots, n$, $s\geq 0$, with coefficients in $\cA$. Clearly
$\cA\subset\hA$, and let
\[
  \wt \theta_i^s=s,\qquad\deg_u\theta^i_s=0.
\]
On $\hA$ we introduce an additional grading, the \emph{theta degree}, such that
$\deg_\theta\theta^s_i=1$, $\deg_\theta u^{i,s}=0$. Since the variables
$\theta$'s are odd, the Grassmann parity of a ($\deg_\theta$-ho\-mo\-ge\-neous)
element $f$ of $\hA$ is $(-1)^{\deg_\theta f}$. The total derivative $\pa$
extends to $\hA$ by
\[
  \pa=\sum_{s\geq 0}\left(u^{i,s+1}\frac{\dev}{\dev
      u^{i,s}}+\theta_i^{s+1}\frac{\dev}{\dev\theta_i^s}\right),
\]
which has Grassmann parity 0 and it is homogeneous of weight 1 and theta degree
0. We always assume that the partial derivatives with respect to odd variables
are left derivations. The derivative $\pa$ splits in two terms homogeneous for
the jet degree, with $\dev_1$ remaining the same as in \eqref{eq:pa-split} and
\begin{equation}\label{eq:pa0-new}
  \dev_0=\sum_{s\geq 1} u^{i,s+1}\frac{\dev}{\dev u^{i,s}}+\sum_{s\geq 0}\theta_i^{s+1}\frac{\dev}{\dev\theta_i^s}.
\end{equation}
We define $\hF=\hA/\pa\hA$ with projection $a\mapsto\int a$; the weight and the
theta degrees are well defined in $\hF$. We denote the homogeneous components
of weight $d$ in $\hA$ (resp. $\hF$) as $\hA_d$ ($\hF_d$) and the components of
theta degree $p$ as, respectively, $\hA^p$ and $\hF^p$. We also write
$\hA^p_d=\hA^p\cap\hA_d$ (and similarly for $\hF^p_d$). Crucially, as it is
showed in \cite{IVV2004,LZ2}, $\hF$ and the space of local poly-vectors
are isomorphic.

We have previously observed how a skew-adjoint differential operator defines a
local bivector. The corresponding element of $\hF^2$ is
\begin{equation}\label{eq:biv-def}
  \mathrm{P}=\frac{1}{2}\int\theta_i P^{ij}\theta_j=\frac{1}{2}\int\sum_{r=0}^K \theta_i p^{ij}_r\theta_j^{K-r}.
\end{equation}
Let $\frac{\delta}{\delta\theta_i}=\sum_s(-\pa)^s\frac{\dev}{\dev\theta_i^s}$
be the variational derivative with respect to the theta variables. Then,
conversely, the operator $P$ can be found as
\begin{equation}\label{eq:dPdtheta}
  \frac{\delta\mathrm P}{\delta\theta_i}=\tfrac12(P(\theta))^i-\tfrac12(P^*(\theta))^i=(P(\theta))^i=\sum_{r=0}^K p^{ij}_r\theta_j^{K-r}.
\end{equation}
In the space $\hF$ we define the $\R$-bilinear bracket
$\hF^p\times\hF^q\to\hF^{p+q-1}$
\begin{equation}\label{eq:Sch-def}
  [\mathrm{P},\mathrm{Q}]:=\int\left(\frac{\delta \mathrm{P}}{\delta
      u^i}\frac{\delta\mathrm{Q}}{\delta\theta_i}+(-1)^p\frac{\delta
      \mathrm{P}}{\delta\theta_i}\frac{\delta \mathrm{Q}}{\delta u^i}\right).
\end{equation}
The operation defined in \eqref{eq:Sch-def} satisfies the graded skewsymmetry
and the graded Jacobi identity of the standard Schouten-Nijenhuis (SN) bracket
\cite{K}; it corresponds to the Schouten bracket introduced in
\cite{Getzler2002,IVV2002,IVV2004} and often used in the context of functional
poly-vector fields (see for example \cite{LZ1, LZ2}) after a shift of theta
degree: however, all the results we use are equivalent.

The bracket \eqref{eq:poissbracket} defined by a bivector $\mathrm{P}$ is
$\{F,G\}=[[\mathrm{P},G],F]$, where the local functionals $F,G\in\hF^0$. The
Hamiltonian vector field $(X_F)^i=P^{ij}\delta H/\delta u^j$ corresponds to the
element $\int X_F^i\theta_i\in\hF^1=-[\mathrm{P},F]$. It is cumbersome but
standard to show that the Jacobi identity of $\{-,-\}$ is equivalent to
$[\mathrm{P},\mathrm{P}]=0$. As it is customary, we call a bivector satisfying
$[\mathrm{P},\mathrm{P}]=0$ a \emph{Poisson bivector}.

In this paper, we rely on the following equivalent definition:
\begin{proposition}[\cite{LZ1}]\label{prop:LZ}
  Let $\mathrm{P}\in\hF^2$ and $D_P\colon\hA\to\hA$ be the Grassmann-odd
  derivation
  \begin{equation}\label{eq:DP-def}
    D_P=\sum_{s\geq 0}\left(\pa^s\left(\frac{\delta\mathrm{P}}{\delta\theta_i}\right)
    \frac{\dev}{\dev u^{i,s}}+\pa^s\left(\frac{\delta\mathrm{P}}{\delta u^i}\right)
    \frac{\dev}{\dev\theta_i^s}\right).
  \end{equation}
  Then $D_P^2=0$ if and only if $\mathrm{P}$ is a Poisson bivector, or --
  equivalently -- if and only if $P^{ij}$ is a Hamiltonian operator.
\end{proposition}
\begin{remark}Observe that $[D_P,\pa]=0$, so that $D_P$ is also well defined in
  $\hF$.
\end{remark}

\subsection{Flat coordinates and the main theorem}

The structure of homogeneous Hamiltonian operators of low weight ($K=0,1,2,3$)
with nondegenerate leading term has been widely investigated
\cite{D93,P,Potemin1991,Potemin1997}; see also
\cite{Mokhov1998RMS,Mokhov1998Harwood}. For arbitrary values of $K$ the
literature is much more scarce -- Novikov conjectured in \cite{Novikov1985},
and Doyle and Pot\"emin independently proved \cite{D93,Potemin1991,Potemin1997}
that the coefficients $p^{ij}_{(K)k}$ of a Hamiltonian operator $P^{ij}$ yield
a \emph{symmetric} and \emph{flat} linear connection with Christoffel symbols
\eqref{eq:Christ}. This means that there exists a canonical system of
coordinates on $M$, defined up to affine transformations, such that
\begin{equation}\label{eq:flat}
  p^{ij}_{(K)k}=0,\qquad p^{ij}_K=\kappa^{ij}.
\end{equation}
For $K=1$, these coordinates are known as the \emph{flat coordinates} of the
metric $g$ (in this case, the connection $\nabla^{(0)}$ is the Levi-Civita connection of $g$ \cite{DN1983}) and are such that the Hamiltonian operator takes a constant form
\begin{equation}\label{eq:normalform-K1}
  P^{ij}=\eta^{ij}D_x.
\end{equation}
For $K=2$ and $K=3$ (see \cite{F,Potemin1997}), the
Hamiltonian operators written in the flat coordinates \emph{of the connection
  $\nabla^{(0)}$} take the form, respectively
\begin{align}\label{eq:normalform-K2}
  P^{ij}_{(K=2)}&=D_x\circ a^{ij}\circ D_x,&&a^{ij}=a^{ij}(u),\\ \label{eq:normalform-K3}
  P^{ij}_{(K=3)}&=D_x\circ Q\circ D_x,&&Q=g^{ij}(u)D_x+c^{ij}_l(u) u^{l,1}.
\end{align}
Note that, in general, there do not exist coordinates such that $a^{ij}$ or $g^{ij}$
take a constant form; $a^{ij}$ and $g^{ij},\, c^{ij}_l$ must fulfill additional
conditions of differential geometric nature \cite{D93,P,Potemin1997}.

Observe that, in all the cases \eqref{eq:normalform-K1},
\eqref{eq:normalform-K2}, \eqref{eq:normalform-K2} not only the Christoffel
symbols of $\nabla^{(0)}$ are vanishing (as expected), but the same is true for
the full terms $p_K$. This observation led Mokhov to formulate the following
conjecture.
\begin{mconjecture}[\cite{Mokhov1998RMS,Mokhov1998Harwood}]
  Let $P^{ij}=\sum_{r=0}^K p^{ij}_r D_x^{K-r}$ be a local homogeneous operator
  of weight $K$. Then there exist local coordinates such that $p^{ij}_K=0$.
\end{mconjecture}
In this paper, we prove
\begin{theorem}\label{thm:main}
  Let $P^{ij}$ be a homogeneous Hamiltonian operator of weight $K\ge1$ as
  in~\eqref{eq:DN}, with $\det g^{ij}=\det p^{ij}_0\neq0$, written in flat
  coordinates~\eqref{eq:flat}. Then $\kappa^{ij}=0$, that is,
  $P^{ij}=Q^{ij}\circ D_x$ with $Q^{ij}=\sum_{s=0}^{K-1}p^{ij}_s
  D^{K-s}$. Equivalently, the functionals $\int u^i\,dx$ are Casimirs of the
  Poisson bracket defined by $P^{ij}$.
\end{theorem}
Skew-adjointness of $P^{ij}$ yields an important immediate consequence.
\begin{corollary}\label{cor:DQD}
  If $K\ge2$, then $P=D_x\circ\tilde Q\circ D_x$, where $\tilde Q$ is a
  differential operator of weight $K-2$ with $\tilde Q^*=-\tilde Q$.
\end{corollary}

For $K=1$, Theorem \ref{thm:main} is immediate:
$p^{ij}_1=p^{ij}_{(1)l}u^{l,1}$, so it vanishes in flat coordinates.

\section{Graded calculus on the \texorpdfstring{$\theta$}{theta}-supermanifold}\label{sec:tools}
Observe that, in view of Proposition \ref{prop:LZ}, we can extract necessary
conditions on the form of $P^{ij}$ by applying $D_P^2$ to any element of
$\hA$. Our strategy for proving Theorem \ref{thm:main} is exploiting the filtration induced by the jet and the
theta degree to read one set of these necessary conditions as a cocycle condition for the Hamiltonian vector fields associated to linear functionals in the flat coordinates, and then using the triviality of the corresponding cohomology group to prove that such functionals are Casimirs. Using the homological properties of the Poisson differential to deduce structural information is an approach that has been widely applied in \cite{CC}. Our computations are greatly indebted to the techniques developed in \cite{CPS16,CPS18}.

\begin{proposition}\label{prop:tool}
  Let $c=(c_1,c_2,\ldots,c_n)\in\mathbb R^n$ be a nonzero vector. If
  $P^{ij}=\sum p^{ij}_{s}D_x^{K-s}$ is a Hamiltonian operator, then
  \begin{equation}\label{eq:closed}
    c_i\,D_P\Big(\int \theta_jp^{ji}_{K}\Big)=0\qquad\text{in }\hF .
  \end{equation}
\end{proposition}
\begin{proof}
  Let $C=\int c_i u^i$ be a local functional, linear in the coordinates. The
  Hamiltonian operator $P^{ij}$ defines a Poisson bivector $\mathrm{P}$ as in
  \eqref{eq:biv-def} and, by \eqref{eq:DP-def} and~\eqref{eq:dPdtheta},
  $D_P C=\int D_P\left( c_iu^i\right)=c_i\int P^{ij}(\theta_j)$. Integrating by
  parts and exploiting the skew-adjointness of $P^{ij}$,
  $D_P\,C=c_i\int\theta_j \left(P^{*}\right)^{ij}(1)=-c_i\int \theta_j
  p^{ji}_K$. Then \eqref{eq:closed} is simply $D_P^2\,C=0$.
\end{proof}

The computation above shows that $X^i=-c_i p^{ji}_K$ is
the Hamiltonian vector field of the functional $C$. In flat
coordinates~\eqref{eq:flat}, $X=-\kappa^{ji}c_i$. We shall show
that~\eqref{eq:closed} rules out the possibility that $\deg_u X>1$, and
therefore forces $X=0$.

By~\cite[Lemma~6]{CC}, we can split $D_P$ according with the jet degree
as $D_P=D_{-1}+D_0+D_1+\cdots$, where
$D_j=[D_P]_j$. In particular,
\begin{equation}\label{eq:Dm1}
  D_{-1}=\sum_{s\ge1}g^{ij}\,\theta_j^{K+s}\frac{\partial}{\partial u^{i,s}} .
\end{equation}
$D_{-1}$ is a $C^\infty(U)$-linear derivation of theta degree $1$, jet degree
$-1$, and weight $K$.

\begin{lemma}\label{lem:basic}
  \begin{enumerate}
  \item $D_{-1}^2=0$ and $[\dev_0,D_{-1}]=0$.
  \item $\ker\dev_0=C^\infty(U)$, i.e.\ the elements $f\in\hA$ with
    $\degu f=\degt f=0$.
  \end{enumerate}
\end{lemma}

\begin{proof}
  (1) From $D_P^2=0$ we have $[D_P^2]_{-2}=D_{-1}^2=0$. From $[\pa,D_P]=0$ we
  have $[\pa,D_P]_{-1}=[\dev_0,D_{-1}]=0$.

  (2) It is immediate to see that if $f\in C^{\infty}(U)$, then $\dev_0
  f=0$. If $f\neq C^{\infty}(U)$, let $N>0$ be the highest integer such that
  $\dev f/\dev u^{i,N}\neq 0$. Then $\dev_0 f$ contains the term
  $u^{i,N+1}\frac{\dev f}{\dev u^{i,N}}\neq 0$, and no other terms of
  $\dev_0 f$ contain $u^{i,N+1}$. $f$, therefore, cannot be in the kernel of
  $\dev_0$ if $\degu f>0$. Similarly, if $\dev f/\dev\theta_{i}^{s}\neq 0$ for
  some $s\geq0$, let $M$ be the highest integer such that the partial
  derivative does not vanish. Similarly as above, $\dev_0 f$ will be of degree
  1 in $\theta_{i}^{N+1}$ and no other terms in $\dev_0 f$ will contain
  $\theta_i^{N+1}$; therefore, an element $f$ such that $\deg_\theta>0$ cannot
  be in the kernel of $\dev_0$.
\end{proof}
Lemma \ref{lem:basic}(2) characterizes the elements in the kernel of $\dev_0$;
with the following lemma, we find a test for the elements in the image of the
total derivative of jet degree 0:
\begin{lemma}\label{lem:notsobasic}
  Let $a\in\hA$ with $\degt a\ge1$. Then $a\in\partial_0\hA$ if and only if
  $\frac{\delta_0a}{\delta\theta_i}=0$ for all $i$, where
  $\frac{\delta_0}{\delta\theta_i}:=\sum_s(-\partial_0)^s\frac{\partial}{\partial\theta_i^s}$.
\end{lemma}
\begin{proof}
  $\dev_0$ is the total derivative for a differential algebra generated by
  $u^{i,s}$ and $\theta_i^s$ (where $u^i$ are regarded as constant), so its
  image must belong to the kernel of the variational derivatives
  \[
    \frac{\delta_0}{\delta u^i}=\sum_{s\geq 1} (-\dev_0)^s\frac{\dev}{\dev
      u^{i,s}},\qquad\frac{\delta_0}{\delta \theta_i}=\sum_{s\geq 0}
    (-\dev_0)^s\frac{\dev}{\dev\theta_i^s}.
  \]
  This can be explicitly derived, as in the standard setting, by observing that
  $[\dev_0,\dev/\dev\theta_i^s]=\dev/\dev\theta_i^{s-1}$. Conversely, if
  $\degt a=p\ge1$, then
  \begin{equation}\label{eq:id}
    \sum_{i,s}\theta_i^s\frac{\dev a}{\dev\theta_i^s}=p\,a.
  \end{equation}
  Using the identity
  \[
    \theta_i^q\frac{\dev a}{\dev\theta_i^p}=-\theta_i^{q-1}\dev_0\frac{\dev
      a}{\dev\theta_i^p}+\dev_0\left(\theta_i^{q-1}\frac{\dev
        a}{\dev\theta_i^p}\right)
  \]
  on the expression~\eqref{eq:id} $s$ times we get
  \[
    p\,a=\sum_i\theta_i\frac{\delta_0 a}{\delta\theta_i}+f,\qquad f=\dev_0 g.
  \]
  Then, since $p a\neq 0$, $\delta_0 a/\delta\theta_i=0$ for all $i$ implies
  $a\in\dev_0 \hA$.
\end{proof}
Let us define $\hA^{(p)}$ as the subspace of elements of $\hA$ of jet degree
at least $p$.
\begin{lemma}[Lowest component]\label{lem:lowest}
  Consider a (nonzero) local vector
  field $X=\int X^i\theta_i$, and let $d_0$ be the least jet degree such that
  $X^i\in\hA^{(d_0)}$ for some $i$. If $D_P\big(\int X^i\theta_i\big)=0$ in
  $\hF$, then
  \[
    D_{-1}\big([X^i]_{d_0}\theta_i\big)\in\partial_0\hA .
  \]
\end{lemma}

\begin{proof}
  If $D_P X=0$ in $\hF$, then $D_P(X^i\theta_i)=\pa Y$ with $Y\in\hA$,
  $\degt Y=2$. Since each homogeneous component $D_j$ of $D_P$ raises $\degu$
  by $j\ge-1$, $D_P(X^i\theta_i)\in\hA^{(d_0-1)}$, so $\pa
  Y\in\hA^{(d_0-1)}$. Let $e$ be the least degree such that
  $Y\in\hA^{(e)}$. By~\eqref{eq:pa0-new}, $[\pa Y]_e=\dev_0[Y]_e$, which is
  nonzero by Lemma~\ref{lem:basic}(2), since $\degt Y=2$: hence $e\ge
  d_0-1$. Moreover,
  \[
    \left[D_P(X^i\theta_i)\right]_{d_0-1}=D_{-1}\left(\left[X^i\right]_{d_0}\theta_i\right),
  \]
  and comparing components of degree $d_0-1$ gives
  $D_{-1}([X^i]_{d_0}\theta_i)=\partial_0[Y]_{d_0-1}$.
\end{proof}

Lemma \ref{lem:lowest} shows that $\int [X^i]_{d_0}\theta_i$ is a cocycle of
$D_{-1}$ acting on $\hF_0:=\hA/\partial_0\hA$. By Lemma~\ref{lem:notsobasic},
this means
\begin{equation}\label{eq:test}
  \frac{\delta_0}{\delta\theta_a}\,D_{-1}\big([X^i]_{d_0}\theta_i\big)=0\qquad\text{for all }a .
\end{equation}

\section{Doyle--Pot\"emin canonical form revisited}

Here, we reprove the results of Doyle and Pot\"emin on homogeneous Hamiltonian operator
of weight $2$ and $3$ with a technique that we are able to use
in the general situation.

\subsection{The case \texorpdfstring{$K=2$}{K=2}}

For $K=2$, in flat coordinates,
\[
  P^{ij}=g^{ij}\pa^2+b^{ij}_ku^{k,1}\pa+\varepsilon^{ij}_{kl}u^{k,1}u^{l,1},\qquad
  g^T=-g,\qquad \varepsilon^{ij}_{kl}=\varepsilon^{ij}_{lk}.
\]
The only partition of $2$ with two parts is $\{1,1\}$. In the notation
of~\cite{F}, $a^{ij}=g^{ij}$, $c^{ij}_k=h^{ij}_{(0)k}$ (which vanishes here)
and $c^{ij}_{kl}=\varepsilon^{ij}_{kl}$.

\begin{proposition}\label{prop:K2}
  If $K=2$, then $\varepsilon^{ij}_{kl}=0$ and $P=\pa\circ g\circ\pa$.
\end{proposition}

\begin{proof}
  \emph{The cocycle.} For a constant covector $c$, the Hamiltonian vector field
  obtained by the linear functional $C= \int c_i u^i$ is $X^i=e^i_{kl}u^{k,1}u^{l,1}$
  with $e^i_{kl}:=\varepsilon^{ij}_{kl}c_j$, symmetric in $k,l$. Here $d_0=2$
  and, by~\eqref{eq:Dm1},
  \[
    D_{-1}(X^i\theta_i)=2\,e^i_{kl}\,g^{km}\,u^{l,1}\,\theta_m^3\,\theta_i .
  \]

  \emph{Reading off one coefficient.} In $\frac{\delta_0}{\delta\theta_a}$ of
  this element, the derivative with respect to $\theta_i$ leaves $\theta^3_m$,
  while the derivative with respect to $\theta_m^3$ gives
  $-(-\partial_0)^3\big(2e^i_{kl}g^{ka}u^{l,1}\theta_i\big)$. The only term
  with $\theta$ undifferentiated is the one where all three $\partial_0$ hit
  $u^{l,1}$. So the coefficient of $\theta_i\,u^{p,4}$ in~\eqref{eq:test} is
  \[
    -2\,e^i_{kp}\,g^{ka}=0 .
  \]
  Since $g$ is invertible, $e=0$. As $c$ is arbitrary, $\varepsilon=0$. In the
  notation of~\cite{F}, $c^{ij}_{kl}=0$ in flat coordinates, which is condition
  (E) there.

  \emph{The canonical form.} Now $P=Q\circ\pa$ with $Q=g\pa+b_ku^{k,1}$. Since
  $g^T=-g$, $Q^*=-\pa\circ g^T+b_k^Tu^{k,1}=g\pa+g_{,k}u^{k,1}+b_k^Tu^{k,1}$,
  so $Q^*(c)=(g_{,k}+b_k^T)u^{k,1}c$. From $P^*=-P$ applied to $c$,
  $\pa(Q^*(c))=0$, hence $Q^*(c)=0$ (Lemma~\ref{lem:basic}). So
  $b_k^{ji}=-g^{ij}_{,k}=g^{ji}_{,k}$, i.e.\ $b_k=g_{,k}$, and
  $P=g\pa^2+g_{,k}u^{k,1}\pa=\pa\circ g\circ\pa$.
\end{proof}

\subsection{The case \texorpdfstring{$K=3$}{K=3}}

For $K=3$, in flat coordinates,
\[
  P^{ij}=g^{ij}\pa^3+P_2^{ij}\pa^2+P_1^{ij}\pa+\varepsilon^{ij}_{kl}u^{k,1}u^{l,2}
  +\varepsilon^{ij}_{klm}u^{k,1}u^{l,1}u^{m,1},\qquad g^T=g,
\]
with $\varepsilon^{ij}_{klm}$ totally symmetric. The partitions of $3$ with at
least two parts are $\{2,1\}$ ($\degu=2$) and $\{1,1,1\}$ ($\degu=3$). For a
constant covector $c$,
$X^i=e^i_{kl}u^{k,1}u^{l,2}+f^i_{klm}u^{k,1}u^{l,1}u^{m,1}$, with
$e^i_{kl}=\varepsilon^{ij}_{kl}c_j$ and
$f^i_{klm}=\varepsilon^{ij}_{klm}c_j$. The two partitions are eliminated in
order of increasing length.

\begin{proposition}\label{prop:K3}
  If $K=3$, then $\varepsilon^{ij}_{kl}=0$, $\varepsilon^{ij}_{klm}=0$, and
  \[
    P=\pa\circ\big(g\,\pa+c_k\,u^{k,1}\big)\circ\pa,\qquad
    c^{ij}_k+c^{ji}_k=g^{ij}_{,k} .
  \]
\end{proposition}
\begin{proof}
Suppose first that $e\neq0$. Then $d_0=2$, $X^{(2)i}=e^i_{kl}u^{k,1}u^{l,2}$, and
\[
  D_{-1}\big(X^{(2)i}\theta_i\big)=e^i_{kl}\big(g^{km}u^{l,2}\theta_m^4
  +g^{lm}u^{k,1}\theta_m^5\big)\theta_i .
\]
In $\frac{\delta_0}{\delta\theta_a}$, the terms with $\theta$ differentiated at
most once come from the derivatives with respect to $\theta^4_m$ and
$\theta^5_m$, i.e.\ from $\partial_0^4\big(e^i_{kl}g^{ka}u^{l,2}\theta_i\big)$
and $-\partial_0^5\big(e^i_{kl}g^{la}u^{k,1}\theta_i\big)$. The coefficients of
$\theta_i\,u^{p,6}$ and of $\theta_i^1\,u^{p,5}$ in~\eqref{eq:test} are
\[
  \big(e^i_{kp}-e^i_{pk}\big)g^{ka}=0,\qquad\big(4\,e^i_{kp}-5\,e^i_{pk}\big)g^{ka}=0,
\]
and that implies $\varepsilon^{ij}_{kl}=0$.

Now we can assume that $X^i=f^i_{klm}u^{k,1}u^{l,1}u^{m,1}$, which means that
$d_0=3$, and
$D_{-1}(X^i\theta_i)=3f^i_{klm}g^{kr}u^{l,1}u^{m,1}\theta_r^4\theta_i$. In
$\frac{\delta_0}{\delta\theta_a}$, the term with $\theta$ undifferentiated
comes from $\partial_0^4\big(3f^i_{klm}g^{ka}u^{l,1}u^{m,1}\theta_i\big)$, and
its coefficient of $\theta_i\,u^{l,5}u^{m,1}$ is $6f^i_{klm}g^{ka}$. So $f=0$,
and $\varepsilon^{ij}_{klm}=0$.

The canonical form is obtained analogously with the case $K=2$. Indeed, we
now have $P=Q\circ\pa$ with $Q=g\pa^2+P_2\pa+P_1$. As for $K=2$, $P^*=-P$
applied to a constant covector gives $\pa(Q^*(c))=0$, hence $Q^*(c)=0$, so
$Q^*$ has no zeroth-order term and $Q^*=R\circ\pa$. Then $Q=-\pa\circ R^*$ and
$P=\pa\circ\tilde Q\circ\pa$ with $\tilde Q=-R^*$ of order $1$, and $P^*=-P$
forces $\tilde Q^*=-\tilde Q$ (see the proof of
Corollary~\ref{cor:DQD}). Writing $\tilde Q=g\pa+c_ku^{k,1}$, the condition
$\tilde Q^*=-\tilde Q$ reads
\[
  -\pa\circ g+c_k^Tu^{k,1}=-g\pa-c_ku^{k,1}\iff c^{ij}_k+c^{ji}_k=g^{ij}_{,k},
\]
using $g^T=g$. Hence $P=\pa\circ\big(g\pa+c_ku^{k,1}\big)\circ\pa$, which is
Potemin's canonical form~\cite{P,FPV}. This proves
Proposition~\ref{prop:K3}.
\end{proof}

We observe that the above result does not exhaust the Jacobi conditions: 
the remaining conditions on $g$ and $c$ can be found in~\cite{P,FPV} 
and do not play any role here.

\section{The general case}
From the discussion of Section \ref{sec:tools} we concluded that the term of the lowest jet degree in the Hamiltonian vector field $P(\delta_u C)$  is a $D_{-1}$-cocycle in $\hF_0$. In the examples above, we imposed the vanishing of the $\delta_{0}$ derivative and, by induction on the jet degree, showed $\kappa^{ij}=0$.

To prove the result in general, we follow the approach of \cite{CC,CPS16,CPS18} and observe that the Hamiltonian vector field is not only a $D_{-1}$-cocycle, but also a $D_{-1}$-coboundary, due to the vanishing of the relevant cohomology groups for $d_0>1$. However, such a boundary must vanish because of the homogeneity of $D_{-1}$ and $\partial_0$ both with respect to the weight and to the jet degree.

\subsection{The formal Poincar\'e lemma}

Let $\hB$ be the polynomial ring in the odd variables  $\theta_i^s$,  with $i=1,\ldots,n$ and $s\le K$ and coefficients given by smooth functions in the variables $u^1,\ldots,u^n$. In other words,  $\hB$ is the exterior algebra over $C^\infty(U)$ generated by the $\theta$ variables of weight $\le K$ and it can be regarded as a subalgebra of $\hA$ of jet degree 0 ($\hB\subset[\hA]_0$): $\hB=C^\infty(U)\big[\theta_i^s:0\le s\le K\big]$.
\begin{lemma}[{\cite[Lemma~7]{CC}}]\label{lem:poincare}
  If $\det g\neq0$, the inclusion $\hB\hookrightarrow\hA$ induces an
  isomorphism $H(\hA,D_{-1})\cong\hB$.
\end{lemma}

The lemma essentially follows from the contractibility of the fibers of the jet space; in~\cite{CC} the proof is obtained showing an explicit homotopy map. Observe that $\degu\hB=0$. Let  $\degu+\degt$ be the degree associated to the filtration $F\hA$ of \cite{CC} -- we call it the \emph{total degree}. Both $D_{-1}$ and $\partial_0$ preserve the total degree, while $D_{-1}$ is homogeneous of theta degree $+1$. We write $H^p_N$ for the cohomology in theta degree $p$ and total degree $N$. By Lemma~\ref{lem:basic}(1), $D_{-1}$ commutes with $\dev_0$ and therefore induces differentials on $\partial_0\hA$ and on
\[
  \hF_0:=\hA/\partial_0\hA .
\]

\begin{proposition}\label{prop:vanishing}
  For $N\ge1$, $H^p_N(\hF_0,D_{-1})=0$ unless $N=p$ or $N=p+1$.
\end{proposition}

\begin{proof}
  By Lemma~\ref{lem:poincare}, $H^p_N(\hA)=0$ unless $N=p$, since $\hB$ has
  $\degu=0$.

  By Lemma~\ref{lem:basic}(2), there is a short exact sequence of complexes
  \[
    0\to C^\infty(U)\to\hA\xrightarrow{\ \partial_0\ }\partial_0\hA\to0,
  \]
  where $C^\infty(U)$ is concentrated in
  $(p,N)=(0,0)$ and is endowed with the zero differential. Its long exact sequence, therefore, gives
  $H^p_N(\partial_0\hA)\cong H^p_N(\hA)$ for $N\ge1$.

  On the other hand, the long exact sequence of $0\to\partial_0\hA\to\hA\to\hF_0\to0$ contains
  \[
    H^p_N(\hA)\to H^p_N(\hF_0)\to H^{p+1}_N(\partial_0\hA),
  \]
  where the latter $H^{p+1}_N(\dev_0\hA)\cong H^{p+1}_N(\hA)$ for $N\geq 1$.
  The left term vanishes unless $N=p$, the right one unless $N=p+1$. So, for $N$ different from both, we have $H^p_N(\hF_0)=0$.
\end{proof}

\subsection{Proofs of the main results}
From the vanishing of $H^1_N$ when $N>2$ (namely, when $d_0>1$), we are ready to prove our main theorem.

\begin{proof}[Proof of Theorem~\ref{thm:main}]
  Suppose $\kappa\neq0$ and let $c \in \R^n$ a nonzero vector. From Proposition \ref{prop:tool} we have that the Hamiltonian vector field of $C=\int c_i u^i$ is $X= \int X^i\theta_i$ with $X^i=-p^{ij}_Kc_j$, and $D_P\int X^i\theta_i=0$.  In flat coordinates \eqref{eq:flat} holds true and $X^i=-\kappa^{ij}c_j$, with $\degu X^i\geq2$; let $d_0\ge2$ be the least jet degree with $[X^i]_{d_0}\neq0$ for some $i$. By Lemma~\ref{lem:lowest}, $\int[X^i]_{d_0}\theta_i$ is a $D_{-1}$-cocycle in $\hF_0$ with
  \[
    p=\degt=1,\qquad N=d_0+1\ge3 .
  \]
  By Proposition~\ref{prop:vanishing} it is a coboundary:
  \[
    [X^i]_{d_0}\theta_i=D_{-1}F+\partial_0Z,\qquad \degt F=0,\quad \degu F=d_0+1
    .
  \]
 Both $D_{-1}$ and $\dev_0$ are homogeneous maps with respect to the weight, being respectively of weight $K$ and of weight $1$. Moreover, $\wt\left([X^i]_{d_0}\theta_i\right)=K$, so we can take $F$ with $\wt F=0$. Both the weight and the theta degree of $F$ are 0, so $F\in C^\infty(U)$: but this contradicts $\degu F=d_0+1$, so it must be $F=0$ and $[X^i]_{d_0}\theta_i\in\dev_0\hA$. However, let $s$ be the hightest weight for the $\theta$ variables in $Z$, $\degt Z=1$. Then $\dev_0 Z$ must contain $\theta_i^{s+1}$ for some $i$ and some $s\geq 1$: but the highest weight of the $\theta$ variables in $X^i\theta_i$ is $0$, so $Z=0$ and $[X^i]_{d_0}\theta_i=0$. This is a contradiction, therefore $\kappa^{ij}=0$ in flat coordinates and
  $P^{ij}=Q^{ij}\circ D_x$.
\end{proof}
\begin{remark} Note that $\kappa^{ij}=0$ holds true only in the flat coordinates of $\nabla^{(0)}$, where $\Gamma^i_{(0)jk}=-g_{js}p_{(K)k}^{si}=0$. In general coordinates, $X^i=-(p^{ij}_{(K)k}u^{k,K}+\kappa^{ij})c_j$ and $d_0=1$. Then $\int [X^i]_{d_0}\theta_i$ is still a $D_{-1}$-cocycle, but it belongs to $H^1_2(\hF_0)$ which is not trivial. We can explicitly compute condition \eqref{eq:test}, which yields
\[
\left(g^{il}p_{(K)l}^{jk}-g^{jl}p_{(K)l}^{ik}\right)c_j\theta_b=0.
\]
From \eqref{eq:Christ} and the non-degeneracy of $g$, this is equivalent to $\Gamma^{j}_{(0)sl}=\Gamma^{j}_{(0)ls}$, the vanishing of the torsion of $\nabla^{(0)}$. This is another independent proof of the symmetry of $\nabla^{(0)}$, obtained with the homological approach (see \cite[Conclusions]{CC}).
\end{remark}
\begin{proof}[Proof of Corollary~\ref{cor:DQD}]
  Let $K\ge2$ and $P=Q\circ D_x$. Applying $P$ to a constant vector $c$ we have $P(c)=0$, and from its skew-adjointness $D_x(Q^*(c))=0$. $Q^*(c)$ is an element of $\cA$ of weight $K-1$, so $\degu Q^*(c)>0$. $D_{x}\vert_{\cA} = \pa = \dev_1+\dev_0$ and, because of the homogeneity of $\pa$, $Q^*(c)\in\ker\dev_0$. By Lemma \ref{lem:basic}(2), $Q^*(c)=0$. Hence the zeroth-order coefficient of $Q^*$ vanishes, and $Q^*=R\circ D_x$ for an operator $R$ of weight $K-2$. Then
  $Q=(R\circ D_x)^*=-D_x\circ R^*$ and
  \[
    P=D_x\circ\tilde Q\circ D_x,\qquad\tilde Q:=-R^* .
  \]
  Finally $(D_x\circ\tilde Q\circ D_x )^*=D_x\circ\tilde Q^*\circ D_x=-D_x\circ \tilde{Q}\circ D_x$, so $P^*=-P$ gives
  $D_x\circ(\tilde Q+\tilde Q^*)\circ D_x=0$, from which $\tilde{Q}^*=-\tilde Q$ ($D_x $ is a non-zero divisor in the ring of differential operators).
\end{proof}

\end{document}